\pdfoutput=1
\documentclass[conference]{IEEEtran}

\usepackage[nobreak]{cite}

\usepackage{amsmath,amssymb}
\usepackage{graphicx}
\usepackage{xcolor}
\usepackage{tikz}
\usetikzlibrary{positioning,arrows.meta,fit,backgrounds,shapes.geometric}
\usepackage{multirow}
\usepackage{array}
\usepackage{url}
\usepackage[hidelinks]{hyperref}
\hypersetup{
  pdftitle={Shuttling Compilation for Dynamic Quantum Programs on QCCD Architectures},
  pdfauthor={Linus Schulte, Robert Wille},
}
\usepackage{orcidlink}

\newcommand{\ex}[1]{\textbf{Example~#1.}}

\begin{document}
\bstctlcite{IEEEexample:BSTcontrol}

\title{Shuttling Compilation for Dynamic Quantum Programs on QCCD Architectures}

\author{\IEEEauthorblockN{Linus Schulte\textsuperscript{1}\,\orcidlink{0009-0002-0964-9087}
  and Robert Wille\textsuperscript{1,2,3}\,\orcidlink{0000-0002-4993-7860}}
\IEEEauthorblockA{\textsuperscript{1}\textit{Chair for Design Automation, Technical University of Munich, Munich, Germany}\\
\textsuperscript{2}\textit{MQSC GmbH, Munich, Germany}\\
\textsuperscript{3}\textit{Software Competence Center Hagenberg GmbH (SCCH), Hagenberg, Austria}\\
\{l.schulte, robert.wille\}@tum.de}}

\maketitle

\begin{abstract}
Dynamic quantum programs use branches and loops, e.g., to react to mid-circuit measurements, a capability required by many fault-tolerant protocols. On \emph{Quantum Charge-Coupled Device} (QCCD) architectures, this control flow also determines when and where ions must be transported, since gates, measurements, and resets can only be executed in localized processing zones. However, existing general-purpose shuttling compilers target static circuits and thus do not natively support such programs. In this work, we comprehensively discuss how such compilers can nevertheless realize dynamic programs by resolving the control flow at compile time. We show that basic approaches cause either exponential compilation effort (to the point where compilations would take years) or substantial avoidable transport overhead, and that maintaining reliability with bounded conditional loops creates a scalability barrier. Building on these insights, we then present the first open ahead-of-time shuttling compiler for general QCCD architectures that preserves nested control flow and thereby avoids both overheads and this barrier. Evaluations on relevant fault-tolerant protocols confirm the analysis. In adaptive error correction, the presented compiler avoids the exponential compilation effort and the unnecessary transport overhead. In repeat-until-success state preparation, it natively supports the conditional loop and thus avoids the scalability barrier. The implementation is publicly available at \url{https://github.com/munich-quantum-toolkit/ionshuttler}.
\end{abstract}

\begin{figure*}[t]
\centering
\includegraphics[width=\textwidth]{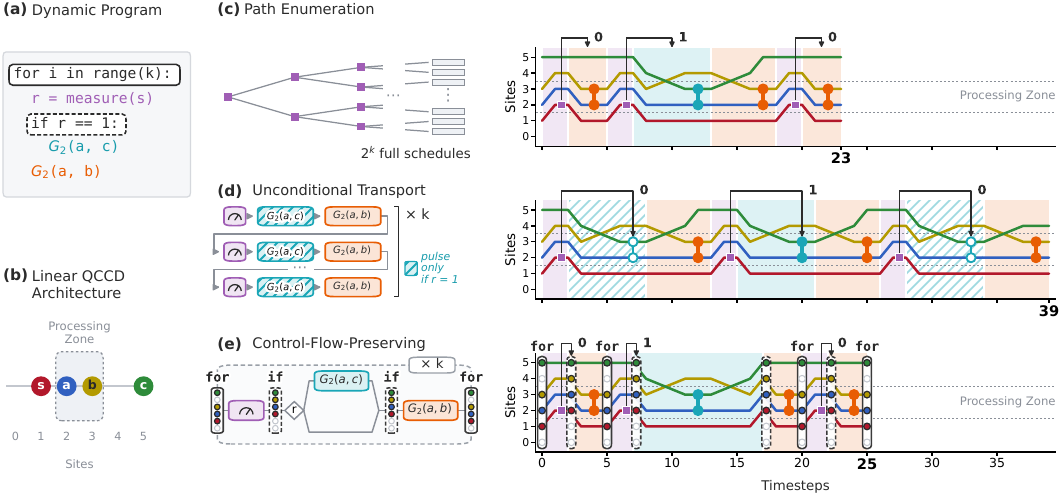}
\caption{\textbf{Three ways to compile a dynamic program for a QCCD
architecture.} \textbf{(a)} The dynamic program. \textbf{(b)} The linear architecture it runs
on, with the initial ion positions. \textbf{(c)--(e)} Path enumeration, unconditional
transport, and control-flow-preserving compilation, with their compiled representations and
resulting schedules for $k=3$ and the outcomes 010.}
\label{fig:motivation}
\end{figure*}

\section{Introduction}
\label{sec:introduction}
Realistic workloads in quantum computing require dynamic programs in which
measurement outcomes steer loops and branches~\cite{Cross2022OpenQASM,Rovara2026Why}. Fault-tolerant quantum computing
is a central use case of this, including error correction that branches on measured
syndromes~\cite{Chamberland2018Flag} and state preparation that repeats until
verification succeeds~\cite{Peham2025Automated}. Trapped-ion \emph{Quantum Charge-Coupled Device} (QCCD) platforms have demonstrated such programs~\cite{Ryan-Anderson2022Implementing,Foss-Feig2023Experimental}. In these architectures, branching not only decides which gates are executed, but also determines whether and how ions must be transported, since gates, measurements, and resets can only be performed in dedicated processing zones. This transport accounts for a substantial share of QCCD schedules and introduces additional noise~\cite{Kaushal2020Shuttlingbased,Pino2021HoneywellQCCD,Moses2023Quantinuum,Ransford2026Helios}. Dedicated shuttling compilers minimize this overhead through placement, routing, and scheduling~\cite{Murali2020Architecting,Saki2022Muzzle,Upadhyay2022ShuttleEfficient,Durandau2023Automated,Ovide2024Scaling,Schoenberger2024Usinga,Schoenberger2025MQTIonShuttler,Schoenberger2025Orchestrating,Wu2025MUSSTI,Bach2026Efficient}.

However, thus far, these general-purpose compilers target static circuits only. Using them for dynamic programs requires resolving the control flow at compile time, i.e., \emph{flattening} the program into static circuits. In this work, we first discuss two basic forms of flattening and highlight their respective overheads and limitations. \emph{Path enumeration} is the most straightforward approach, which compiles one schedule per execution path, but requires exponential compilation effort. \emph{Unconditional transport} instead brings the classical concept of if-conversion~\cite{Allen1983Conversion} to shuttling compilation, keeping the transport of all branches in one schedule. This keeps compilation cheap, but causes substantial avoidable transport overhead, as seen in recent experiments~\cite{Brown2023Advances,Perlin2026Faulttolerant}. Moreover, both forms must bound conditional loops artificially~\cite{Rovara2026Why}, which creates a scalability barrier as the workload grows.

We then outline how preserving the control flow avoids both the overheads and the barrier: each circuit block is compiled only once with fixed ion positions at its boundaries, and at run time, a controller selects the next schedule block according to the original control flow. Existing work leverages this only in parts. Control-flow-aware mappers preserve branches and loops, but target platforms with static qubits~\cite{Benbetka2026Mapping,Zou2024LightSABRE}. Machine-specific QCCD stacks realize dynamic programs, but either support only limited control flow or depend on dedicated run-time compilation infrastructure~\cite{Brown2023Advances,Ransford2026Helios,Perlin2026Faulttolerant,Proctor2026Benchmarking}.

Building on these insights, we present a compilation pipeline that addresses all these shortcomings by preserving the control flow and compiling individual circuit blocks with interchangeable static shuttling compilers as backends. To the best of our knowledge, this work is the first to comprehensively discuss the shuttling compilation of dynamic programs and to provide an ahead-of-time compiler that preserves their control flow for general QCCD architectures.

Evaluations on relevant use cases from fault-tolerant quantum computing, inspired by recent demonstrations on state-of-the-art QCCD hardware~\cite{Ryan-Anderson2021Realization,Perlin2026Faulttolerant}, confirm this analysis. In adaptive flag-based error correction, path enumeration quickly becomes infeasible, with extrapolated compile times reaching years, while unconditional transport yields schedules with substantial avoidable transport overhead. The presented control-flow-preserving compiler matches or beats the stronger of the two in both metrics. In repeat-until-success state preparation, the presented compiler natively supports the conditional loop and thus avoids the scalability barrier of flattening.

The remainder of this paper is structured as follows: Section~\ref{sec:background} reviews the background, Section~\ref{sec:shuttling-dynamic} discusses shuttling compilation of dynamic programs, Section~\ref{sec:compiler} presents the compiler, Section~\ref{sec:evaluation} evaluates it, and Section~\ref{sec:conclusion} concludes.

\section{Background}
\label{sec:background}

To keep this paper self-contained, the following reviews dynamic quantum programs and QCCD shuttling constraints.

\subsection{Dynamic Quantum Programs}
\label{sec:dynamic-programs}
A static quantum circuit defines a fixed sequence of operations to be executed. A dynamic
quantum program, on the other hand, is dynamically composed of multiple such circuits,
which we refer to as \emph{circuit blocks}. The program's \emph{control flow} governs the selection, ordering, and repetition of these blocks and may depend on mid-circuit measurement outcomes. It can be represented as a \emph{control-flow graph}, whose nodes are circuit blocks and
whose directed edges describe possible transitions between them. The control
flow may include conditional branches (\texttt{if}/\texttt{else}) and loops
that repeat a block either for a fixed number of times (\texttt{for}) or as
long as a run-time condition holds (\texttt{while})
\cite{Cross2022OpenQASM,Rovara2026Why}.
Fault-tolerant quantum computing routinely relies on such constructs, for example in stabilizer-based error correction
that branches on syndromes~\cite{Chamberland2018Flag} and state preparation
that repeats until verification succeeds~\cite{Peham2025Automated}.

\noindent\ex{1}\ \textit{Consider the toy program shown in
Figure~\ref{fig:motivation}(a), where $G_2(x,y)$ denotes an abstract two-qubit
gate on ions $x$ and $y$. The \texttt{for}-loop repeats its body $k$ times. In
each iteration, measuring $s$ produces the classical bit $r$, and the nested \texttt{if} executes
$G_2(a,c)$ only if $r=1$. The operation $G_2(a,b)$ runs after the branch in
every iteration. The program can be interpreted as an abstraction of adaptive
error correction, where $s$ is a syndrome ion, $G_2(a,c)$ is a conditional
recovery operation, and $G_2(a,b)$ is the intended operation, which runs either
directly in case of no error or otherwise after the recovery.}

\subsection{Quantum Charge-Coupled Device Architecture}
\label{sec:qccd}
The \emph{Quantum Charge-Coupled Device} (QCCD) architecture scales trapped-ion
quantum computers beyond a single ion crystal by distributing ions across multiple trapping sites~\cite{Kielpinski2002Architecture,Pino2021HoneywellQCCD}.
Effective all-to-all connectivity is established by shuttling ions
between trapping sites, and potentially permuting ions via physical swaps~\cite{Kaushal2020Shuttlingbased,Moses2023Quantinuum}. A QCCD may consist of a
single linear segment or closed loop, or of multiple segments connected through
junctions~\cite{Pino2021HoneywellQCCD,Moses2023Quantinuum,Ransford2026Helios}. Gate
operations, state preparation, and measurement are usually only available at designated
processing zones~\cite{Kielpinski2002Architecture}. Together, the localized operation constraint and ion
transport capabilities give rise to the shuttling compilation problem: For a
given circuit, transport must be scheduled so that the ions involved in
each gate occupy a common processing zone when the gate
executes.

Shuttling compilers commonly produce schedules of gate, measurement, reset, and transport operations over discrete timesteps~\cite{Murali2020Architecting,Saki2022Muzzle,Upadhyay2022ShuttleEfficient,Ovide2024Scaling,Schoenberger2025MQTIonShuttler}. The \emph{schedule length}, i.e., the total number of timesteps required for execution, is a central compilation objective.

\noindent\ex{2}\ \textit{Consider the linear QCCD architecture shown in Figure~\ref{fig:motivation}(b), with ions $a$, $b$, $c$, and $s$, as well as one processing zone. Ions $a$ and $b$ start in the processing zone, while $c$ starts at the far end. For a gate $G_2(a,c)$, a shuttling compiler would first have to generate the transport that brings $a$ and $c$ into the processing zone together, for example by scheduling a physical swap of ions $b$ and $c$. The right-hand sides of Figure~\ref{fig:motivation}(c)--(e) show examples of the resulting schedules.}

\section{Shuttling Compilation of Dynamic Programs}
\label{sec:shuttling-dynamic}

Shuttling compilation for QCCD architectures has been studied extensively~\cite{Murali2020Architecting,Saki2022Muzzle,Upadhyay2022ShuttleEfficient,Durandau2023Automated,Ovide2024Scaling,Schoenberger2025MQTIonShuttler,Wu2025MUSSTI,Bach2026Efficient}. However, existing shuttling compilers primarily target static circuits and do not natively support the control flow of dynamic programs. In the following, we discuss ways of using these static compilers for dynamic programs by resolving the control flow at compile time, together with their overheads and limitations. We then illustrate how the program's control flow can be preserved to avoid these shortcomings.

\subsection{Flattening Dynamic Programs}
\label{sec:flattening}

Static shuttling compilers accept only static circuits, i.e., flat sequences of operations without branches or loops. To use these compilers, a dynamic program must thus be \emph{flattened}, i.e., converted into one or more such static circuits at compile time. This involves several steps. First, loops with a fixed number of iterations (\texttt{for}) are unrolled, i.e., their body is repeated that many times within one long circuit. Second, conditional branches (\texttt{if}/\texttt{else}) must be flattened, which usually takes one of two basic forms.

\subsubsection{Path Enumeration}
\label{sec:path-enumeration}
Path enumeration creates a separate circuit for each outcome of every conditional branch. This yields one end-to-end circuit for every possible path through the control-flow graph. A static shuttling compiler then compiles a full schedule for each of these paths. At run time, the controller selects from the precompiled schedules the one that corresponds to the observed measurement outcomes. This allows each schedule to be optimized for its respective path; however, it requires compiling and storing an exponential number of schedules, which quickly becomes infeasible~\cite{Tripier2025Maximizing}.

\noindent\ex{3}\ \textit{The left-hand side of Figure~\ref{fig:motivation}(c) illustrates path enumeration for the toy program. The loop is unrolled into $k$ iterations, and each measurement of $s$ splits every path in two, which yields $2^k$ full circuits that must be compiled and stored. The right-hand side shows the schedule for $k=3$ and outcomes 010. Since this schedule is tailored to exactly this scenario, it executes in only 23 timesteps. Here, $2^3=8$ such schedules suffice, but for $k=20$ more than a million would be required---rendering path enumeration practically infeasible.}

\subsubsection{Unconditional Transport}
\label{sec:unconditional-transport}
Unconditional transport instead resolves conditional branches by if-conversion~\cite{Allen1983Conversion}. It keeps the gates of all outcomes in a single circuit and attaches the branch condition to each conditional gate. A static compiler then compiles this circuit into a schedule containing the transport required for all these gates. At run time, the controller suppresses a gate when its condition is false, but the associated transport is still executed. This approach therefore requires compiling only one circuit, but may execute transport that the observed outcomes do not require~\cite{Brown2023Advances,Perlin2026Faulttolerant}.

\noindent\ex{4}\ \textit{The left-hand side of Figure~\ref{fig:motivation}(d) illustrates unconditional transport for the toy program. The loop is unrolled, and every iteration contains the block with $G_2(a,c)$ (hatched). The right-hand side shows how the compiler schedules the transport that enables $G_2(a,c)$ (swapping ions $b$ and $c$) in every iteration, even though the gate itself is executed only if the preceding measurement yields 1 (filled versus hollow gate). For the shown example of $k=3$ and outcomes 010, the gate executes only in the second iteration, making the transport redundant in the first and last iterations. The resulting schedule length of 39 timesteps reflects a substantial overhead compared to the 23 timesteps of path enumeration.}

Both approaches thus incur overhead from flattening the program's control flow: path enumeration involves compiling and storing exponentially many schedules, while unconditional transport increases schedule length through transport for branches that are not taken.

Finally, conditional loops (\texttt{while}) repeat a block until a run-time condition is met. Since the number of iterations is unknown at compile time, such a loop cannot be unrolled into a finite circuit: path enumeration would need arbitrarily many schedules, and unconditional transport an arbitrarily long one. Flattening must therefore bound the iteration count~\cite{Rovara2026Why} and thus compiles only a restricted set of executions. This is a qualitative limitation, since, whenever iterations beyond the bound would be needed, the program as a whole fails.

\begin{figure*}[!t]
\centering
\begin{tikzpicture}[
  font=\footnotesize,
  box/.style={draw=gray!70, rounded corners=2pt, align=center,
    minimum height=1.25cm, text width=3.3cm, inner sep=3pt},
  ours/.style={box, draw=blue!60!black, fill=blue!7},
  oursfit/.style={draw=blue!60!black, fill=blue!7, rounded corners=2pt,
    inner sep=3pt},
  arr/.style={-{Stealth[length=2mm]}, gray!60!black},
  lab/.style={font=\scriptsize, text=gray!30!black, align=center},
  blk/.style={rounded corners=1pt, line width=0.6pt, inner sep=1.5pt,
    font=\scriptsize, text=ink},
  blkm/.style={blk, draw=measure, fill=measurefill},
  blkac/.style={blk, draw=gateac, fill=gateacfill},
  blkab/.style={blk, draw=gateab, fill=gateabfill},
  dec/.style={diamond, aspect=1, draw=blue!60!black, fill=white,
    inner sep=0.8pt, font=\scriptsize},
  line/.style={blue!60!black, line width=0.5pt},
  flow/.style={line, -{Stealth[length=1.3mm]}},
  bit/.style={font=\tiny, text=blue!60!black, inner sep=1pt},
]
\definecolor{ink}{HTML}{2B2B2B}
\definecolor{measure}{HTML}{A05EB5}
\definecolor{measurefill}{HTML}{F0E5F3}
\definecolor{gateac}{HTML}{1AA6B7}
\definecolor{gateacfill}{HTML}{DAF1F3}
\definecolor{gateab}{HTML}{E85D04}
\definecolor{gateabfill}{HTML}{FBE5D7}
\coordinate (p) at (0, 0);
\node[blkm, anchor=west, minimum width=0.4cm] (m) at (p)
  {\vphantom{$G_2(a,c)$}};
\draw[ink, line width=0.5pt] ([xshift=-0.11cm, yshift=-0.05cm]m.center)
  arc (180:0:0.11cm);
\draw[ink, line width=0.5pt, line cap=round] ([yshift=-0.05cm]m.center)
  -- ++(55:0.13cm);
\node[dec, right=0.25cm of m] (dec) {$r$};
\node[blkac, anchor=west] (ac) at ([xshift=0.4cm, yshift=0.4cm]dec.east)
  {$G_2(a,c)$};
\path (ac.west |- dec) ++(0, -0.4) coordinate (skipin);
\path (ac.east |- dec) ++(0, -0.4) coordinate (skipout);
\path (ac.east |- dec) ++(0.4, 0) coordinate (join);
\node[blkab, anchor=west] (ab) at ([xshift=0.25cm]join) {$G_2(a,b)$};
\draw[flow] (m) -- (dec);
\draw[flow] (dec.east) to[out=0, in=180]
  node[bit, pos=0.35, above left] {1} (ac.west);
\draw[line] (dec.east) to[out=0, in=180]
  node[bit, pos=0.35, below left] {0} (skipin) -- (skipout)
  to[out=0, in=180] (join);
\draw[line] (ac.east) to[out=0, in=180] (join);
\draw[flow] (join) -- (ab);

\path (ac.north) ++(0, 0.2) coordinate (over);
\coordinate (loopout) at (ab.east |- over);
\coordinate (loopin) at (m.west |- over);
\draw[flow] (ab.east) to[out=0, in=0] (loopout) --
  node[bit, font=\scriptsize, above] (times) {$\times k$} (loopin)
  to[out=180, in=180] (m.west);
\path (m.west) ++(-0.3, 0) coordinate (bendin);
\path (ab.east) ++(0.3, 0) coordinate (bendout);

\node[fit=(m)(ac)(ab)(skipin)(times)(bendin)(bendout), inner sep=0pt]
  (chart) {};
\node[anchor=south, text width=3.3cm, align=center] (outlabel)
  at ([yshift=0.1cm]chart.north)
  {\textbf{Schedule program}\\ schedule blocks in place\\ of circuit blocks};
\begin{scope}[on background layer]
\node[oursfit, fit=(outlabel)(chart)] (out) {};
\end{scope}

\node[ours, anchor=north east] (comp) at ([xshift=-0.8cm]out.north west)
  {\textbf{Control-flow-preserving compiler}\\ circuit blocks,\\ boundary positions};
\node[box, left=0.8cm of comp] (core)
  {\textbf{MQT Core}\\ QCO dialect, native gates\\[2pt]
  \includegraphics[height=0.42cm]{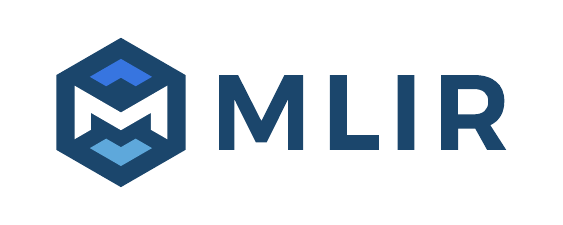}};
\node[box, left=0.8cm of core] (qasm)
  {\textbf{OpenQASM 3}\\ measure, reset,\\ if, for, while};
\draw[arr] (qasm) -- (core);
\draw[arr] (core) -- (comp);
\draw[arr] (comp.east) -- (comp.east -| out.west);

\node[box, below=1.4cm of comp] (static)
  {\textbf{Static shuttling compiler}\\ (IonShuttler)\\ linear, ring, grid};
\draw[arr] ([xshift=-0.3cm]comp.south) --
  node[lab, left] {circuit block \\ \&\\ start and end positions}
  ([xshift=-0.3cm]static.north);
\draw[arr] ([xshift=0.3cm]static.north) --
  node[lab, right] {schedule block \\ \&\\ end positions}
  ([xshift=0.3cm]comp.south);
\node[lab, below=0pt of static] {once per block, never per path};
\end{tikzpicture}
\caption{\textbf{Compiler overview.} The presented compiler splits the program into circuit blocks and compiles them with a static shuttling compiler using fixed boundary positions. The output is a schedule program, preserving the input control flow with each circuit block replaced by a schedule block.}
\label{fig:overview}
\vspace{-0.2cm}
\end{figure*}

\subsection{Preserving Control Flow}
\label{sec:preserving}

As discussed above, flattening a program's control flow for compilation with static compilers incurs overhead and has limitations. To avoid these, a compiler may preserve the control flow by splitting the program into circuit blocks, compiling each block individually, and replacing each circuit block in the program with its compiled schedule block. We refer to the result as a \emph{schedule program}. At run time, a controller can then follow the program’s original control-flow graph and select the next schedule block based on the observed outcomes. To ensure that the schedule blocks fit together, each block’s compilation is constrained so that its boundary ion positions match those of every possible predecessor and successor.

\noindent\ex{5}\ \textit{The program shown in Figure~\ref{fig:motivation}(a) can be split into three circuit blocks: the measurement, $G_2(a,c)$, and $G_2(a,b)$. The left-hand side of Figure~\ref{fig:motivation}(e) illustrates how fixing the ion positions at the block boundaries allows the control flow to be preserved while each block is compiled individually. At run time, the original control flow determines which of the compiled schedule blocks are next. The loop body needs to be compiled only once rather than $2^k$ times, and no transport associated with $G_2(a,c)$ is executed when its branch is not taken. As shown on the right-hand side, for $k=3$ and outcomes 010, the resulting schedule takes 25 timesteps, close to the 23 timesteps of the tailored path-enumeration schedule and well below the 39 timesteps of unconditional transport. The small overhead of 2 timesteps reflects returning to the fixed boundary positions between schedule blocks.}

Like unconditional transport, preserving control flow thus produces a single compiled program, and, like path enumeration, it skips the transport of branches that are not taken. It combines the advantages of both approaches at the price of regular returns to fixed boundary positions.

Nevertheless, existing compilers realize this only in parts. Machine-specific QCCD stacks preserve selected control-flow elements to enable experiments, and patent literature outlines conditional ion transport~\cite{Brown2023Advances,Chernoguzov2026Quantum}, but reported implementations are tied to specific architectures, limited in their supported control-flow structures, and largely proprietary. Dynamic-program mappers preserve branches and loops for superconducting architectures, but do not compile physical ion transport~\cite{Benbetka2026Mapping,Zou2024LightSABRE}. The Helios architecture avoids flattening by compiling ion transport at run time on dedicated control hardware~\cite{Proctor2026Benchmarking,Ransford2026Helios}. However, since compilation at run time must finish during execution, its feasibility and effectiveness generally depend on the architecture, the workload, and the available control hardware. To the best of our knowledge, there is no open ahead-of-time shuttling compiler for general QCCD architectures that preserves nested branches and loops, and no prior work quantifies the overheads and limitations of flattening against preserving the control flow.

\bigskip

In summary, flattening a dynamic program for a static shuttling compiler either compiles exponentially many schedules or executes avoidable transport, and flattening conditional loops creates a scalability barrier. Preserving the control flow avoids these overheads and limitations. In the following, we present an ahead-of-time compiler that realizes this strategy for general QCCD architectures (Section~\ref{sec:compiler}). Its evaluation on two fault-tolerant workloads confirms the above analysis (Section~\ref{sec:evaluation}).

\section{Control-Flow-Preserving Shuttling Compilation}
\label{sec:compiler}

This section describes the implementation details of the proposed control-flow-preserving shuttling compilation pipeline, illustrated in Figure~\ref{fig:overview}. We first outline how the frontend represents control flow in MLIR, then how the compiler enforces consistent ion positions at control-flow boundaries, and finally how static shuttling backends compile the resulting circuit blocks. Without loss of generality, we use the publicly available MQT IonShuttler~\cite{Schoenberger2025MQTIonShuttler} as QCCD compiler backend, MQT Core~\cite{Burgholzer2026Focus} as compiler infrastructure, and OpenQASM~3 as input format.

\subsection{Circuit Blocks and Control Flow}
\label{sec:blocks}
The existing frontend reads dynamic quantum programs in OpenQASM~3 through the QCO dialect of MQT
Core~\cite{Burgholzer2026Focus}, which represents the program in MLIR~\cite{Lattner2021MLIR} and preserves its branches and loops.
The compiler partitions straight-line operations into circuit blocks, where a branch keeps its condition over measurement outcomes, while a loop keeps either its fixed count or its entry and repeat conditions. Each circuit block is compiled only once, and all iterations of a loop reuse it. Stable measurement identifiers preserve these conditions through nested control flow. The frontend therefore preserves the input program's control flow without requiring a dedicated language or intermediate representation.

\begin{table*}[t]
\centering

\tikzset{
  site/.style={fill=gray!20!black, inner sep=0pt, minimum size=1.6pt,
    circle},
  track/.style={draw=gray!60, line width=0.5pt},
  pz/.style={draw=red!45, line width=3.2pt, line cap=round},
  junction/.style={draw=gray!20!black, fill=white, inner sep=0pt,
    minimum size=2.4pt, rectangle},
}
\newcommand{\archlinear}{%
  \begin{tikzpicture}[x=0.036cm, site/.append style={minimum size=1.3pt}]
  \draw[track] (0,0) -- (47,0);
  \foreach \z in {5,17,29,41} \draw[pz] (\z,0) -- (\z+1,0);
  \foreach \s in {0,...,47} \node[site] at (\s,0) {};
  \end{tikzpicture}}
\newcommand{\archring}{%
  \begin{tikzpicture}[site/.append style={minimum size=1.3pt}]
  \draw[track, rounded corners=0.21cm] (-0.90,-0.21) rectangle (0.90,0.21);
  \draw[pz] (-0.552,0.210) -- (-0.467,0.210);
  \draw[pz] (0.467,0.210) -- (0.552,0.210);
  \draw[pz] (0.552,-0.210) -- (0.467,-0.210);
  \draw[pz] (-0.467,-0.210) -- (-0.552,-0.210);
  \foreach \x/\y in {-0.467/0.210, -0.382/0.210, -0.297/0.210, -0.212/0.210, -0.127/0.210,
    -0.042/0.210, 0.042/0.210, 0.127/0.210, 0.212/0.210, 0.297/0.210,
    0.382/0.210, 0.467/0.210, 0.552/0.210, 0.637/0.210, 0.722/0.208,
    0.801/0.178, 0.862/0.120, 0.896/0.042, 0.896/-0.042, 0.862/-0.120,
    0.801/-0.178, 0.722/-0.208, 0.637/-0.210, 0.552/-0.210, 0.467/-0.210,
    0.382/-0.210, 0.297/-0.210, 0.212/-0.210, 0.127/-0.210, 0.042/-0.210,
    -0.042/-0.210, -0.127/-0.210, -0.212/-0.210, -0.297/-0.210, -0.382/-0.210,
    -0.467/-0.210, -0.552/-0.210, -0.637/-0.210, -0.722/-0.208, -0.801/-0.178,
    -0.862/-0.120, -0.896/-0.042, -0.896/0.042, -0.862/0.120, -0.801/0.178,
    -0.722/0.208, -0.637/0.210, -0.552/0.210}
    \node[site] at (\x,\y) {};
  \end{tikzpicture}}
\newcommand{\archgrid}{%
  \begin{tikzpicture}[x=0.26cm, y=0.26cm]
  \foreach \r in {0,...,3} \draw[track] (0,\r) -- (3,\r);
  \foreach \c in {0,...,3} \draw[track] (\c,0) -- (\c,3);
  \foreach \r in {1,2} \foreach \c in {0,2}
    \draw[pz] (\c+0.3,\r) -- (\c+0.7,\r);
  \foreach \r in {0,...,3} \foreach \c in {0,...,2} {
    \node[site] at (\c+0.33,\r) {}; \node[site] at (\c+0.67,\r) {};
    \node[site] at (\r,\c+0.33) {}; \node[site] at (\r,\c+0.67) {};
  }
  \foreach \r in {0,...,3} \foreach \c in {0,...,3}
    \node[junction] at (\c,\r) {};
  \end{tikzpicture}}
\newcommand{\archcell}[2]{%
  \begin{tabular}{@{}c@{}}\csname arch#1\endcsname\\[1pt]
  \scriptsize #2\end{tabular}}
\definecolor{comparisonbetter}{RGB}{0,100,70}
\definecolor{comparisonworse}{RGB}{150,30,45}
\newcommand{\better}[1]{\textcolor{comparisonbetter}{#1}}
\newcommand{\worse}[1]{\textcolor{comparisonworse}{#1}}
\footnotesize
\renewcommand{\arraystretch}{1.35}
\setlength{\tabcolsep}{2.8pt}
\caption{Compile time and schedule length (in timesteps) for adaptive flag-based error correction over $d$ rounds.}
\label{tab:results}
\newlength{\valw}\newlength{\delw}
\setlength{\delw}{1.0cm}
\setlength{\valw}{\dimexpr(\textwidth-2.8cm-2\delw-20\tabcolsep-7\arrayrulewidth)/6\relax}
\newcolumntype{V}{>{\raggedleft\arraybackslash}p{\valw}}
\newcolumntype{D}{>{\raggedleft\arraybackslash}p{\delw}}
\begin{tabular}{@{}>{\centering\arraybackslash}p{1.9cm}|>{\centering\arraybackslash}p{0.35cm}>{\centering\arraybackslash}p{0.55cm}|V|V|V|V|V|VDD@{}}
\hline
\multirow{2}{*}{Architecture} & \multirow{2}{*}{$d$} & \multirow{2}{*}{Ions}
  & \multicolumn{2}{c|}{Path enumeration}
  & \multicolumn{2}{c|}{Unconditional transport}
  & \multicolumn{4}{c}{Control-flow-preserving} \\
 & & & \shortstack{Compile\\time} & \shortstack{Schedule\\length}
  & \shortstack{Compile\\time} & \shortstack{Schedule\\length}
  & \shortstack{Compile\\time} & \shortstack{Schedule\\length} & vs.\ PE & vs.\ UT \\
\hline
\multirow{4}{*}{\archcell{linear}{Linear}} & 3 & 9 & $1.7\,\mathrm{s}$ & $9\,022$ & $0.19\,\mathrm{s}$ & $12\,637$ & $0.13\,\mathrm{s}$ & $9\,835$ & $\worse{+9\%}$ & $\better{-22\%}$ \\
 & 5 & 24 & $\approx 5.5\,\mathrm{h}$ & $189\,883$$^{*}$ & $6.9\,\mathrm{s}$ & $252\,200$ & $3.1\,\mathrm{s}$ & $190\,134$ & $\worse{+0.1\%}$ & $\better{-25\%}$ \\
 & 7 & 42 & $\approx 21\,\mathrm{y}$ & $1.4\!\cdot\!10^{6}$$^{*}$ & $58.0\,\mathrm{s}$ & $2.1\!\cdot\!10^{6}$ & $21.2\,\mathrm{s}$ & $1.3\!\cdot\!10^{6}$ & $\better{-9\%}$ & $\better{-37\%}$ \\
 & 9 & 66 & $\approx 2\!\cdot\!10^{6}\,\mathrm{y}$ & $5.8\!\cdot\!10^{6}$$^{*}$ & $606\,\mathrm{s}$ & $9.3\!\cdot\!10^{6}$ & $152\,\mathrm{s}$ & $5.8\!\cdot\!10^{6}$ & $\better{-0.9\%}$ & $\better{-38\%}$ \\
\hline
\multirow{4}{*}{\archcell{ring}{Ring}} & 3 & 9 & $4.1\,\mathrm{s}$ & $7\,636$ & $0.45\,\mathrm{s}$ & $9\,068$ & $0.27\,\mathrm{s}$ & $7\,777$ & $\worse{+2\%}$ & $\better{-14\%}$ \\
 & 5 & 24 & $\approx 15.5\,\mathrm{h}$ & $152\,420$$^{*}$ & $15.5\,\mathrm{s}$ & $221\,468$ & $6.7\,\mathrm{s}$ & $156\,943$ & $\worse{+3\%}$ & $\better{-29\%}$ \\
 & 7 & 42 & $\approx 56\,\mathrm{y}$ & $977\,031$$^{*}$ & $161\,\mathrm{s}$ & $1.5\!\cdot\!10^{6}$ & $58.0\,\mathrm{s}$ & $972\,480$ & $\better{-0.5\%}$ & $\better{-34\%}$ \\
 & 9 & 66 & $\approx 4\!\cdot\!10^{6}\,\mathrm{y}$ & $3.7\!\cdot\!10^{6}$$^{*}$ & $1\,013\,\mathrm{s}$ & $5.5\!\cdot\!10^{6}$ & $479\,\mathrm{s}$ & $3.7\!\cdot\!10^{6}$ & $\better{-2\%}$ & $\better{-34\%}$ \\
\hline
\multirow{4}{*}{\archcell{grid}{Grid}} & 3 & 9 & $47.5\,\mathrm{s}$ & $8\,601$ & $8.2\,\mathrm{s}$ & $11\,617$ & $2.9\,\mathrm{s}$ & $9\,250$ & $\worse{+8\%}$ & $\better{-20\%}$ \\
 & 5 & 24 & $\approx 7\,\mathrm{d}$ & $97\,743$$^{*}$ & $861\,\mathrm{s}$ & $147\,132$ & $117\,\mathrm{s}$ & $100\,096$ & $\worse{+2\%}$ & $\better{-32\%}$ \\
 & 7 & 42 & $\approx 346\,\mathrm{y}$ & $444\,095$$^{*}$ & $11\,811\,\mathrm{s}$ & $705\,987$ & $848\,\mathrm{s}$ & $470\,939$ & $\worse{+6\%}$ & $\better{-33\%}$ \\
 & 9 & 66 & -- & -- & -- & -- & -- & -- & -- & -- \\
\hline
\end{tabular}

\smallskip
\parbox{\textwidth}{\scriptsize $\approx$ marks compile times extrapolated from sampled paths~\cite{Knuth1975Estimating}, $^{*}$ marks schedule lengths averaged over sampled outcomes (standard error ${<}\,1.5\%$).}

\end{table*}

\begin{figure}[t]
\centering
\includegraphics[width=\columnwidth]{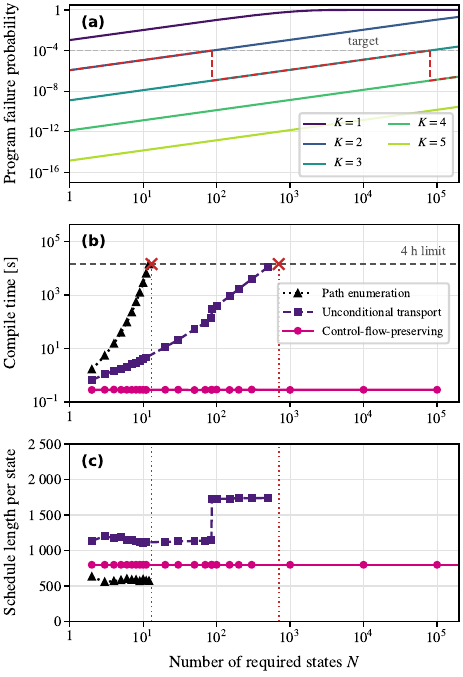}
\caption{\textbf{Attempt bound, compile time, and schedule length of repeat-until-success state preparation over the problem size.} \mbox{\textbf{(a)} Probability} that at least one preparation exceeds the attempt bound $K$. \textbf{(b)} Compile time and \textbf{(c)} schedule length per state, with the smallest $K$ that meets the target in (a).}
\label{fig:rus}

\end{figure}

\subsection{Boundary Positions}
\label{sec:boundary-positions}
The compiler processes the circuit blocks in program order. For each block, the static backend receives the start positions and returns the schedule block together with the positions in which it ends. To make all paths composable, every path through a conditional branch is constrained to end in the same positions, and every loop body in its initial positions. The last block of each branch and of each loop body therefore also receives target positions, which the employed backend must accept. Work that depends on a measurement outcome starts after the measurement and a fixed feedback delay.

\subsection{Schedule Program and Validation}
\label{sec:schedule-program}
The compiler replaces each circuit block in the input program with its schedule block
while preserving branches and loops. The size of the output schedule program
therefore grows with the input program rather than with its number of paths.
The compilation workload passed to the static shuttling compiler backend similarly grows with the circuit blocks rather than with the number of control-flow paths. The schedule
program also considers the feedback delay. In the execution model, a controller
evaluates conditions and maintains loop counters, but starts a
measurement-dependent schedule block only after this delay has elapsed.

The implementation validates each schedule block against its circuit and the
hardware model. It also checks that every preceding block leaves the ions where
the block starts. Hence, the validated blocks can be safely combined
along any control-flow path and across loop iterations. Every resulting program
execution is therefore valid by construction. The implementation uses existing static compilers for linear,
ring, and grid architectures. Further architecture classes and compiler
backends can be integrated without changing the overall control-flow-preserving compilation framework.

\section{Evaluation}
\label{sec:evaluation}

The three ways of compiling dynamic programs discussed in Section~\ref{sec:shuttling-dynamic} were evaluated on relevant use cases from fault-tolerant quantum computing, inspired by recent demonstrations of fault-tolerant protocols on state-of-the-art QCCD hardware~\cite{Ryan-Anderson2021Realization,Perlin2026Faulttolerant}. Adaptive flag-based error correction exposes the overheads of flattening branches as the code distance grows, and repeat-until-success state preparation exposes the scalability barrier created by flattening conditional loops. This section presents the results after outlining the shared evaluation setup.

\subsection{Hardware Model and Evaluation Setup}
\label{sec:setup}
We consider linear and ring architectures as well as grids of junctions connected by segments holding up to two ions. The layouts grow with the number of required ions, from 2 to 8 processing zones and from $3\times3$ to $6\times6$ grid junctions. All three strategies from Section~\ref{sec:shuttling-dynamic} start from the same initial ion placement and use the same timing profile and identical default configurations of the respective static compiler backends. Since schedule length depends on the measurement outcomes, we report its expected value. In both case studies, we sample the outcomes with Stim~\cite{Gidney2021Stim} under a circuit-level depolarizing noise model, where every reset, gate, and measurement fails with probability $p=10^{-4}$. This model serves only to sample branching behavior, and we infer no logical error rates. We measure compile times on an Intel Core Ultra 7 258V processor, with a limit of 4\,h per compilation. The implementation is publicly available in MQT IonShuttler as part of the Munich Quantum Toolkit~\cite{Schoenberger2025MQTIonShuttler,Wille2024MQT}, and the evaluation scripts and results are archived on Zenodo~\cite{Schulte2026DynamicArtifact}.

\subsection{Adaptive Flag-Based Error Correction}
\label{sec:flag}
The first case study quantifies the overheads associated with flattening measurement-conditioned branches (\texttt{if}) and loops over a fixed number of rounds (\texttt{for}). We consider $d$ rounds of the adaptive flag protocol for the hexagonal color-code family at distances $d=3,5,7,9$~\cite{Chamberland2018Flag}, motivated by recent QCCD demonstrations of real-time error correction~\cite{Ryan-Anderson2021Realization,Perlin2026Faulttolerant}. Each round repeats syndrome extractions that measure all stabilizers with flag circuits. It stops once the syndrome repeats, and syndrome changes or flags trigger a final extraction without flags. We study how the three strategies scale to code distances beyond the demonstrated size.

Table~\ref{tab:results} reports compile times and schedule lengths for all three strategies. For control-flow-preserving compilation, it also gives the change in schedule length relative to path enumeration (PE) and to unconditional transport (UT).

The results confirm the analysis of Section~\ref{sec:shuttling-dynamic}. Path enumeration does not scale and is practical only for the smallest instances: it becomes prohibitively expensive from $d=5$ on, with extrapolated compile times reaching millions of years at $d=9$. Unconditional transport compiles much faster, but yields long schedules, since it plans transport for every syndrome extraction in every round, even where not required. In contrast, control-flow-preserving compilation both compiles quickly and yields short schedules. Since the loop body is compiled only once rather than unrolled over all $d$ rounds, it compiles on average 62\% faster than unconditional transport. By avoiding the transport of extractions that are not required, it reduces schedule length by 29\% on average relative to unconditional transport. It stays on average within 2\% of the schedule length of path enumeration, well inside the per-instance spread from $-9\%$ to $+9\%$. Control-flow-preserving compilation thus matches or beats the stronger form of flattening in each metric, without the drawback of either. No strategy completes the largest grid instance within the 4\,h limit, which reflects a limitation of the static grid backend.

\subsection{Repeat-Until-Success State Preparation}
\label{sec:rus}
The second case study examines the limitation of flattening conditional loops (\texttt{while}) with measurement-dependent iteration counts. We study repeat-until-success state preparation, a practical example of such a loop that features in recent demonstrations on QCCD hardware~\cite{Brown2023Advances}. The considered programs prepare $N$ logical $\lvert0\rangle_L$ states of the \mbox{distance-3} color code one after another on one set of eight ions using a preparation-and-verification circuit taken from~\cite{Peham2025Automated}. Each attempt prepares and verifies a candidate state, where a failed verification resets the ions and repeats the attempt. This models a factory-like setting in which each verified state is consumed before the next one is prepared.

Flattening the repeat-until-success loop requires imposing an artificial bound of $K$ attempts per state preparation. If any of the $N$ preparations needs more than that, the program fails. Figure~\ref{fig:rus}(a) shows this failure probability over $N$ for different $K$, calculated under independent attempts as $1-(1-q^K)^N$, where $q\approx0.1\%$ is the failure probability of an individual attempt under the considered noise model. For any given $K$, this probability remains non-zero and grows with $N$, such that $K$ must increase by one whenever $N$ grows by roughly three orders of magnitude, as indicated by the dashed highlight for an example target of $10^{-4}$.

To quantify the cost of imposing this bound, we compile the protocol on the $3\times3$ grid architecture. Figure~\ref{fig:rus}(b) and~(c) show the resulting compile times and expected schedule lengths, where the markers in (b) indicate the compile-time limit. Path enumeration must compile one schedule for each of the $K^N$ combinations of stopping points, so its compile time grows exponentially with $N$. Unconditional transport plans for all $K$ attempts of every preparation and thus produces schedules approximately $K$ times as long as path enumeration. As $K$ grows with $N$, this overhead increases in steps that align with those in Figure~\ref{fig:rus}(a), as seen around $N=10^2$. Control-flow-preserving compilation, on the other hand, requires no bound and compiles the loop body only once. Its compile time is therefore constant, and the method scales to arbitrary $N$. The expected schedule length remains above that of path enumeration, reflecting the overhead from the ions having to return to the fixed boundary positions, but below that of unconditional transport because transport for attempts that are not needed is avoided.

In summary, flattening conditional loops creates a scalability barrier, where maintaining a fixed reliability target requires the loop bound to grow with the workload, which in turn increases either compile time or schedule length. Preserving the control flow avoids introducing this barrier. It compiles the loop body only once and supports arbitrary $N$ with constant compile time and constant expected schedule length per state.

\section{Conclusion}
\label{sec:conclusion}
This work comprehensively discusses how static shuttling compilers can realize dynamic programs on QCCD architectures. Flattening the control flow causes either exponential compilation effort or substantial avoidable transport, while flattening conditional loops creates a scalability barrier as the workload grows. We illustrate how preserving the control flow avoids these overheads and does not require an artificial loop bound, and present the first open ahead-of-time compiler that realizes this strategy for general QCCD architectures. Evaluations on relevant fault-tolerant protocols confirm this analysis: in adaptive flag-based error correction, the compiler avoids the overheads of flattening, and in repeat-until-success state preparation, it natively supports the conditional loop and thus avoids the scalability barrier. The open implementation provides a modular baseline for future work on ahead-of-time shuttling compilation of dynamic quantum programs.

\section*{Acknowledgment}
The authors acknowledge funding from the European Research Council (ERC) under the European Union’s Horizon 2020 research and innovation program grant agreement No. 101001318 and No. 101114305 (“MILLENION-SGA1” EU Project), and the Munich Quantum Valley (MQV K5 + K7), which is supported by the Bavarian state government with funds from the Hightech Agenda Bayern Plus. Furthermore, this work was supported by the BMFTR under grant numbers 13N17298 and 01MQ25001I, the Deutsche Forschungsgemeinschaft (DFG, German Research Foundation) under grant number 563436708 (SYNQ). AI-based tools were used to support code generation, language editing and manuscript preparation. All AI-assisted output was critically reviewed and verified by the authors, who take responsibility for the content of the manuscript.

\bibliographystyle{IEEEtran}
\bibliography{IEEEtran-control,bib}

\end{document}